\documentclass[a4paper,USenglish]{lipics-v2021}
\usepackage{xcolor}
\usepackage{todonotes}

\pdfoutput=1 
\hideLIPIcs  

\title{Clique-width is para-NP-complete} 

\author{Jakub Balab\' an}{Faculty of Informatics, Masaryk University, Brno, Czechia}{jakbal@mail.muni.cz}{https://orcid.org/0000-0002-2475-8938}{Brno Ph.D. Talent Scholarship Holder – Funded by the Brno City Municipality}

\authorrunning{Jakub Balab\' an}



\EventEditors{John Q. Open and Joan R. Access}
\EventNoEds{2}
\EventLongTitle{42nd Conference on Very Important Topics (CVIT 2019)}
\EventShortTitle{CVIT 2019}
\EventAcronym{CVIT}
\EventYear{2019}
\EventDate{December 24--27, 2019}
\EventLocation{Little Whinging, United Kingdom}
\EventLogo{}
\SeriesVolume{42}
\ArticleNo{23}

\usepackage{tikz}
\usetikzlibrary{positioning, shapes.geometric}
\usetikzlibrary{arrows}
\usetikzlibrary{fit}
\usepackage{mathrsfs}
\usetikzlibrary{arrows}
\usetikzlibrary{backgrounds}
\usetikzlibrary{hobby}
\usetikzlibrary{decorations.markings}
\usetikzlibrary{positioning}
\usetikzlibrary{math}

\usepackage[ruled, vlined, linesnumbered]{algorithm2e}
\usepackage{booktabs}
\usepackage{pgfplots}
\usepackage{adjustbox}
\usepackage{floatrow}
\usepackage{caption}

\newcommand{\sep}{\;|\;}

\newcommand{\ca}{\mathcal}

\DeclareMathOperator{\cw}{cw}

\newcommand{\FPT}{\textsf{FPT}\xspace}
\newcommand{\NP}{\textsf{NP}\xspace}
\newcommand{\paraNP}{\textsf{para-NP}\xspace}
\newcommand{\Pp}{\textsf{P}\xspace}
\newcommand{\XP}{\textsf{XP}\xspace}
\newcommand{\MSO}{\textsf{MSO}\xspace}

\newcommand{\problemdef}[3]{%
\medskip
    \par\noindent
    \fbox{%
        \begin{minipage}{\dimexpr\linewidth-2\fboxsep-2\fboxrule\relax}
            \raggedright
            \textsc{#1}\par\smallskip
            \textit{Input:} #2\par\smallskip
            \textit{Question:} #3
        \end{minipage}%
    }%
    \par\medskip
}

\newtheorem{invariant}[theorem]{Invariant}

\begin{document}
\nolinenumbers

\maketitle

\begin{abstract}
Clique-width is a well-known graph parameter.
In 2009, Fellows, Rosamond, Rotics, and Szeider proved that if $k$ is part of the input, it is \NP-complete to decide whether a graph has clique-width at most $k$.
We prove that recognizing graphs of clique-width at most 92 is \NP-complete.
This rules out an exact \FPT or \XP algorithm for this problem parameterized by $k$ unless $\Pp = \NP$. 
\end{abstract}

\section{Introduction}\label{sec:intro}
Clique-width was introduced by Courcelle, Engelfriet, and Rozenberg~\cite{courcelle-engelfriet-rozenberg-1993}.
It can be viewed as a dense analogue of tree-width.
The main motivation for studying clique-width comes from Courcelle, Makowsky, and Rotics~\cite{courcelle-makowsky-rotics-2000}: they proved that for every fixed $k$, any graph problem expressible in $\MSO_1$ logic can be solved in linear time given a $k$-expression for the graph, which is a certificate of clique-width at most $k$.

Fellows, Rosamond, Rotics, and Szeider~\cite{fellows-rosamond-rotics-szeider-2009} proved that if $k$ is part of the input, it is \NP-complete to decide whether a graph has clique-width at most $k$, and they asked whether graphs of clique-width at most $k$ can be recognized in polynomial time when $k$ is a fixed constant.
We answer this question negatively unless $\Pp = \NP$.

\begin{theorem}\label{thm:main}
It is \NP-complete to decide whether a graph has clique-width at most $92$.
\end{theorem}

We remark that Theorem~\ref{thm:main} implies that deciding clique-width at most $k$ is \paraNP-complete~\cite{DBLP:series/txtcs/FlumG06} parameterized by $k$. 
We did not make an effort to minimize the bound $92$.

\subparagraph*{AI disclosure}
The idea for the reduction was obtained using ChatGPT (Astra 6.3). The author subsequently refined the arguments and rewrote the exposition for clarity. All arguments were carefully checked by the author, who takes full responsibility for their correctness.

\section{Preliminaries}\label{sec:prelims}

All graphs in this paper are finite, simple, and undirected.
For an integer $k$, we use $[k]$ to denote the set $\{1, \ldots, k\}$.
For integers $i\le j$, we write $[i,j]=\{i,i+1,\ldots,j\}$.

The \emph{clique-width} of a graph $G$, denoted $\cw(G)$, is the smallest integer $k$ such that some coloring of $G$ is the value of a \emph{$k$-expression} defined by the following operations:
\begin{itemize}
\item create a new vertex of color $i$ for some $i\in [k]$;
\item take the disjoint union of two colored graphs;
\item for distinct $i,j\in[k]$, add all missing edges between vertices of color $i$ and vertices of color $j$;
\item for some $i,j \in [k]$, recolor each vertex of color $i$ to color~$j$.
\end{itemize}

Now we define the decision problem we will reduce from.

\problemdef{Unary 3-Partition}{positive integers $m,b$ and
$a_1,\ldots,a_{3m}$ written in unary, satisfying
$\sum_{i=1}^{3m}a_i=mb$ and $b/4<a_i<b/2$ for every $i\in[3m]$.}
{Is there a partition $\ca P$ of $[3m]$ into triples such that for every
$\{i,j,k\}\in\ca P$, we have $a_i+a_j+a_k=b$?}

\textsc{Unary 3-Partition} is \NP-complete~\cite{DBLP:books/fm/GareyJ79}.
We will assume that the integers $a_1,\ldots,a_{3m}$ and $b$ are all even: the problem is \NP-complete even under this assumption, since it suffices to double the integers $a_1,\ldots,a_{3m}$ and $b$.

\section{Reduction}\label{sec:reduct}

Let us fix an instance $\ca I = (m, b, a_1, \ldots, a_{3m})$ of \textsc{Unary 3-Partition}.
Deciding whether a graph has clique-width at most $k$ belongs to \NP~\cite{fellows-rosamond-rotics-szeider-2009}.
Thus, to prove Theorem~\ref{thm:main}, it suffices to construct in polynomial time a graph $G$ such that $\cw(G) \le 92$ if and only if $\ca I$ is a YES-instance.

In Section~\ref{sub:constr}, we construct the graph $G$ in polynomial time.
In Section~\ref{sub:p-to-e}, we construct a $92$-expression whose value is $G$, given a partition $\ca P$ certifying that $\ca I$ is a YES-instance.
Finally, in Section~\ref{sub:e-to-p}, we extract such a partition $\ca P$ from any $92$-expression for $G$.

\subsection{Construction of the graph}\label{sub:constr}

First, we construct a graph $H$, and then we combine several disjoint copies of $H$ with additional vertices to obtain $G$.
The copies of $H$ will be linearly ordered and we will use so-called \emph{roles} to determine the connections between different copies.
More precisely, each vertex $u \in V(H)$ will receive a role $\rho(u)$ and a set $R(u)$ of roles: a vertex $v$ in an earlier copy will be adjacent to $u$ if and only if $\rho(v) \in R(u)$.
Informally, the roles will correspond to colors in a $92$-expression of $G$.

For $i \in [0, 3]$, let $\ca B^i = \left\{B_j^i \sep j \in [14]\right\}$, and let $\ca C = \left\{C_j^i \sep i \in [10], j \in \{0,1\}\right\}$.
The set of roles is $\ca R = \{A_1,A_2,A_3\} \cup \bigcup_{i=0}^3 \ca B^i \cup \ca C$.
Observe that there is a gap of $13$ between the number $79$ of roles and the number of colors in a $92$-expression.

\subparagraph*{Vertices of $H$}
The vertex set of $H$ will be the disjoint union of several \emph{groups}, see Figure~\ref{fig:construction}. Let $n := m \cdot b$. For every $i \in [0, n]$, there is a group $X_i$, and for every $i \in [n]$, there is a group $Y_i$. Recall that $a_i$'s are the input integers. For every $i \in [3m]$, there are groups $Z^i_1, \ldots, Z^i_{a_i}$.
We call each group an $\alpha$-group for $\alpha \in \{X, Y, Z\}$, according to the letter used to denote it.

Before we continue, we provide a brief motivation for the following technical construction.
The vertices and edges of the $X$- and $Y$-groups will enforce the following linear order.
\begin{equation}\label{eq:order}
 X_0 \prec Y_1 \prec X_1 \prec Y_2 \prec X_2 \prec \cdots \prec Y_n \prec X_n.
\end{equation}
Informally, given any $92$-expression for $G$, we will find a copy of $H$ and a path in the expression tree along which the $X$- and $Y$-groups appear in the order $\prec$.
Moreover, exactly one $Z$-group will appear together with each $Y$-group.
We can therefore view the $Y$-groups as positions to which the $Z$-groups are assigned.
The $Z$-groups corresponding to each item $i \in [3m]$ will be connected by a path.
An additional vertex in each of the groups $X_b,X_{2b},\ldots,X_{mb}$ will prevent such a path from crossing the boundary between two consecutive intervals of $b$ positions.
Consequently, each interval will correspond to a triple of items of total size $b$.

Now we define the vertices contained in every group.
Every group $W$ contains a vertex $u_W$, and we define $\rho(u_W)$ and $R(u_W)$ as follows.
\[
\rho(u_W) =
\begin{cases}
  A_1 & \text{if $W$ is an $X$-group},\\
  A_2 & \text{if $W$ is a $Y$-group},\\
  A_3 & \text{if $W$ is a $Z$-group}
\end{cases}
\qquad
R(u_W) =
\begin{cases}
  \ca B^1 \cup \ca B^2 & \text{if } W = X_0,\\
  \ca B^1 & \text{if } W = X_j,\;\; j \in [n],\\
  \ca B^0 \cup \ca C & \text{if } W = Y_j,\;\; j \in [n-1],\\
  \ca B^3 \cup \ca C & \text{if } W = Y_n,\\
  \ca B^3 & \text{if $W$ is a $Z$-group}.
\end{cases}
\]

Moreover, every group $W$ contains vertices $\{v_W^B \sep B \in \ca B(W)\}$, where $\rho(v_W^B) = B$, $R(v_W^B) = \emptyset$, and
\[
\ca B(W) =
\begin{cases}
  \ca B^0 & \text{if } W = X_j,\;\; j \in [0, n-1],\\
  \ca B^1 & \text{if $W$ is a $Y$-group},\\
  \ca B^2 & \text{if $W$ is a $Z$-group},\\
  \ca B^3 & \text{if } W = X_n.
\end{cases}
\]

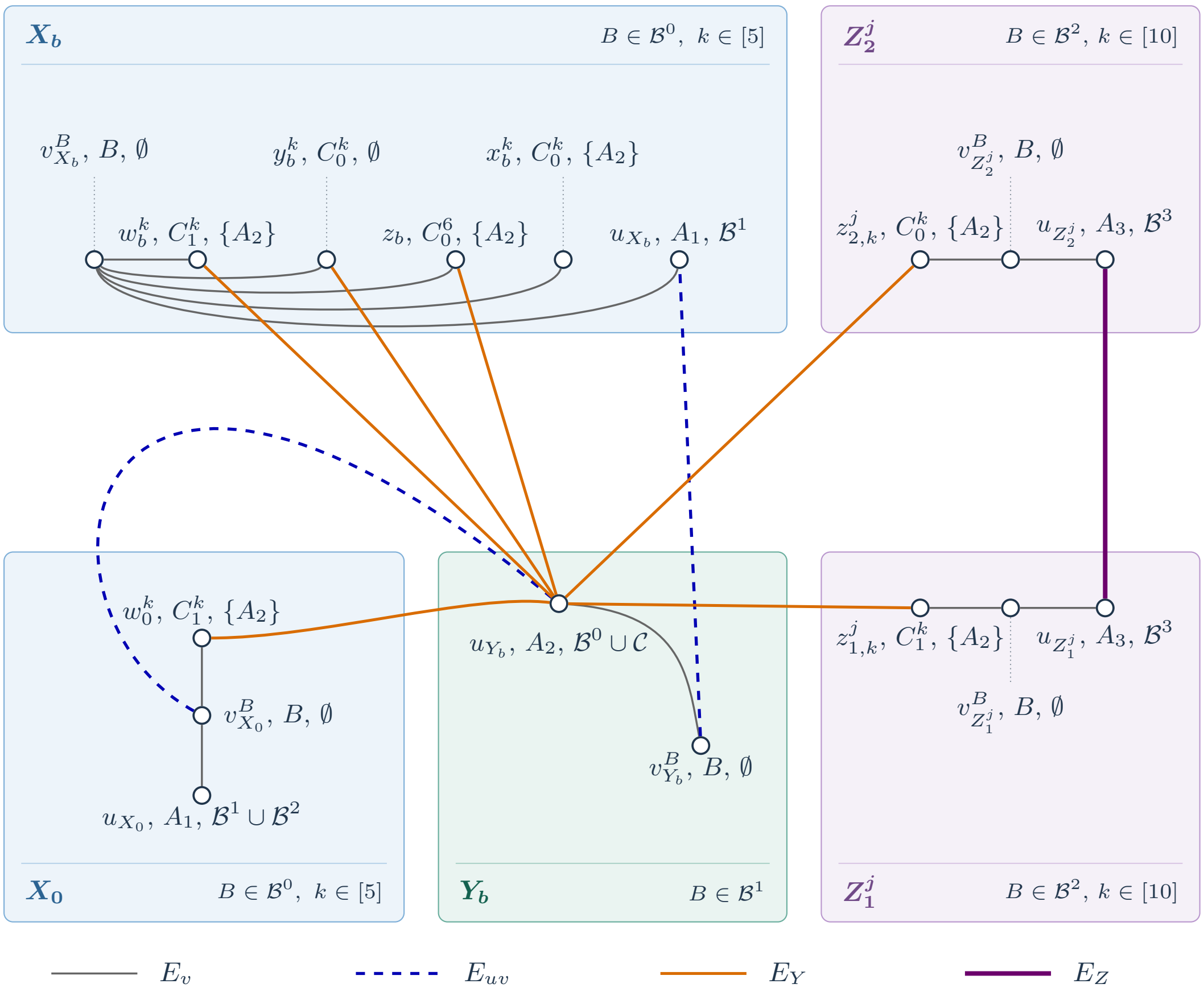
\begin{figure}[h]
\centering
\ifdefined\usetikzlibrary\else
  \documentclass[tikz,border=4pt]{standalone}
  \usepackage{amsmath,amssymb}
  \newcommand{\Hstandalone}{}
  \begin{document}
\fi
\begin{tikzpicture}[x=1cm,y=-1cm,font=\small,
 dot/.style={circle,draw=ink,fill=white,line width=.7pt,inner sep=0pt,minimum size=5.5pt},
 guard/.style={draw=gray!80!black,line width=.65pt},
 earlier/.style={draw=blue!70!black,line width=1pt,dashed},
 pathlink/.style={draw=violet!85!black,line width=1.5pt},
 fan/.style={draw=orange!85!black,line width=.95pt},
 every node/.style={text=ink}]
\definecolor{ink}{HTML}{20354B}
\definecolor{sky}{HTML}{3984C3}
\definecolor{mint}{HTML}{198269}
\definecolor{lilac}{HTML}{9561B4}
\newcommand{\Hgroup}[8]{%
 \draw[rounded corners=3pt,draw=#6!65,fill=#6!9]
   (#2,#3) rectangle (#4,#5);
 \pgfmathsetmacro{\Hhead}{#3>5?#5-.35:#3+.35}
 \pgfmathsetmacro{\Hrule}{#3>5?#5-.68:#3+.68}
 \node[anchor=west,text=#6!75!black] at (#2+.12,\Hhead) {$\boldsymbol{#1}$};
 \node[anchor=east,font=\scriptsize] at (#4-.12,\Hhead)
   {$B\in\mathcal B^{#7}#8$};
 \draw[#6!35] (#2+.2,\Hrule)--(#4-.2,\Hrule);}
\Hgroup{X_b}{0}{0}{9.1}{3.8}{sky}{0}{,\ k\in[5]}
\Hgroup{Z^j_2}{9.5}{0}{13.9}{3.8}{lilac}{2}{,\,k\in[10]}
\Hgroup{X_0}{0}{6.35}{4.65}{10.65}{sky}{0}{,\ k\in[5]}
\Hgroup{Y_b}{5.05}{6.35}{9.1}{10.65}{mint}{1}{}
\Hgroup{Z^j_1}{9.5}{6.35}{13.9}{10.65}{lilac}{2}{,\,k\in[10]}
\newcommand{\HV}[7]{%
 \node[dot] (#1) at (#2,#3) {};
 \node[font=\footnotesize,#4,inner sep=2pt] at (#1) {$#5,\,#6,\,#7$};}
\HV{vx}{1.05}{2.95}{above=10mm}{v_{X_b}^B}{B}{\emptyset}
\HV{wx}{2.25}{2.95}{above=2pt}{w_b^k}{C^k_1}{\{A_2\}}
\HV{yx}{3.75}{2.95}{above=10mm}{y_b^k}{C^k_0}{\emptyset}
\HV{zx}{5.25}{2.95}{above=2pt}{z_b}{C^6_0}{\{A_2\}}
\HV{xx}{6.5}{2.95}{above=10mm}{x_b^k}{C^k_0}{\{A_2\}}
\HV{ux}{7.85}{2.95}{above=2pt}{u_{X_b}}{A_1}{\mathcal B^1}
\HV{ua}{2.3}{9.18}{below}{u_{X_0}}{A_1}{\mathcal B^1\cup\mathcal B^2}
\HV{va}{2.3}{8.25}{right=5pt}{v_{X_0}^B}{B}{\emptyset}
\HV{wa}{2.3}{7.35}{above=2pt}{w_0^k}{C^k_1}{\{A_2\}}
\HV{uy}{6.45}{6.95}{below=6pt}{u_{Y_b}}{A_2}{\mathcal B^0\cup\mathcal C}
\HV{vy}{8.1}{8.6}{below}{v_{Y_b}^B}{B}{\emptyset}
\foreach \i/\parity/\y/\yy/\pos in {1/1/7.0/7.0/below,2/0/2.95/2.95/above}{
 \HV{z\i}{10.65}{\y}{\pos=2pt}{z^j_{\i,k}}{C^k_{\parity}}{\{A_2\}}
 \HV{v\i}{11.7}{\yy}{\pos=9mm}{v^B_{Z^j_\i}}{B}{\emptyset}
 \HV{u\i}{12.8}{\y}{\pos=2pt}{u_{Z^j_\i}}{A_3}{\mathcal B^3}}
\foreach \p in {vx,yx,xx,v2} \draw[ink!50,thin,densely dotted] (\p.north)--++(0,-.87);
\draw[ink!50,thin,densely dotted] (v1.south)--++(0,.76);
\draw[guard] (ua)--(va);
\draw[guard] (va)--(wa);
\draw[guard] (uy) .. controls +(1.45,.1) and +(-.15,-.8) .. (vy);
\draw[guard] (vx)--(wx);
\foreach \p/\d in {yx/.26,zx/.48,xx/.74,ux/1.0}
 \draw[guard] (vx) .. controls +(.25,\d) and +(-.2,\d) .. (\p);
\foreach \i in {1,2} \draw[guard] (z\i)--(v\i)--(u\i);
\draw[earlier] (va) .. controls +(-2.25,-1.25) and +(-5.65,-4.65) .. (uy);
\draw[earlier] (vy)--(ux);
\draw[pathlink] (u1)--(u2);
\draw[fan] (uy) .. controls +(-1,-.12) and +(1.35,0) .. (wa);
\foreach \p in {wx,yx,zx} \draw[fan] (uy)--(\p);
\draw[fan] (uy)--(z1);
\draw[fan] (uy)--(z2);
\foreach \x/\style/\lab in {0/guard/v,3.54/earlier/uv,7.08/fan/Y,10.62/pathlink/Z}{
 \draw[\style] (\x+.55,11.25)--++(1,0);
 \node[anchor=west] at (\x+1.68,11.25) {$E_{\lab}$};}
\end{tikzpicture}%
\ifdefined\Hstandalone\end{document}\fi
\caption{An illustration of the construction of $H$.  The filled rectangles represent the groups. Each vertex $v$ is labeled with its name, $\rho(v)$, and $R(v)$, in this order. Vertices indexed by $B$ or $k$ represent families
of vertices with the indicated index ranges.
The $v$-vertices of each group form a clique.
Edge colors indicate the four edge sets defining $E(H)$.
The integer $j$ belongs to $[3m]$ and $b$ is the even integer from the \textsc{Unary 3-Partition} instance (the figure assumes $m > 1$ so that $b < n$).
}\label{fig:construction}
\end{figure}

The following table gives the remaining vertices of each group and their roles.
Observe that for $i\in[n]$, the vertex $z_i$ exists if and only if $b$ divides $i$.
Also observe that the lower index in the role of $w_i^j$ is shifted compared to $x_i^j$ and $y_i^j$.

\begin{center}
\renewcommand{\arraystretch}{1.25}
\begin{tabular}{@{}llll@{}}
\toprule
Group & Vertex $v$ & $\rho(v)$ & $R(v)$\\
\midrule
$X_i$, $i \in [0,n]$ & $w_i^j$, $j \in [5]$ & $C^j_{(i+1) \bmod 2}$ & $\{A_2\}$\\
$X_i$, $i \in [n]$ & $x_i^j$, $j \in [5]$ & $C^j_{i \bmod 2}$ & $\{A_2\}$\\
$X_i$, $i \in [n]$ & $y_i^j$, $j \in [5]$ & $C^j_{i \bmod 2}$ & $\emptyset$\\
$X_{i \cdot b}$, $i \in [m]$ & $z_{i\cdot b}$ & $C^6_0$ & $\{A_2\}$\\
$Z^i_j$, $i \in [3m]$, $j \in [a_i]$ & $z_{j,k}^i$, $k \in [10]$ & $C^k_{j \bmod 2}$ & $\{A_2\}$\\
\bottomrule
\end{tabular}
\end{center}

We call each vertex an $\alpha$-vertex for $\alpha \in \{u, v, w, x, y, z\}$, according to the letter used to denote it.

\subparagraph*{Edges of $H$}

Let $\ca G$ be the set of all groups.
Recall that $V(H) = \bigcup_{W \in\ca G} W$.
Each $v$-vertex is adjacent to every other vertex of its own group, i.e., we define
\[
  E_v = \{uv_W^B \sep W\in\ca G,\ B\in\ca B(W),\ u\in W\setminus\{v_W^B\}\}.
\]

The $u$-vertices of the $Z$-groups induce $3m$ disjoint paths, one for each input integer $a_i$, i.e., we define
\[
  E_Z = \{u_{Z^i_j}u_{Z^i_{j+1}} \sep i\in[3m],\ j \in [a_i - 1]\}.
\]

For each $X$- or $Y$-group $W$ in the order $\prec$ defined in Equation~\eqref{eq:order}, we join $u_W$ to the $v$-vertices
in earlier groups whose roles belong to $R(u_W)$, i.e., we define
\[
  E_{uv} = \{u_W v_{W'}^B \sep W, W' \text{ are $X$- or $Y$-groups}, W' \prec W,\ B\in\ca B(W')\cap R(u_W)\}.
\]
Finally, we connect the $u$-vertices of the $Y$-groups to several other vertices of $H$. Let $\ca Z$ be the set of all $z$-vertices, i.e.,
\[
  \ca Z = \{z_{i\cdot b} \sep i\in[m]\}
  \cup \{z_{j,k}^i \sep i\in[3m],\ j\in[a_i],\ k\in[10]\}.
\]
For each $i\in[n]$, let
\[
\begin{aligned}
  T_i = {}  \ca Z &\cup \{w_j^k \sep j\in[0,n]\setminus\{i-1\},\ k\in[5]\}\\
           & {}\cup \{x_j^k \sep j\in[n]\setminus\{i\},\ k\in[5]\}\\
            & {}\cup \{y_j^k \sep j\in[i],\ k\in[5]\}.
\end{aligned}
\]
Now we are ready to define $E_Y = \{u_{Y_i}v \sep i\in[n],\ v\in T_i\}$ and $E(H) = E_v\cup E_Z\cup E_{uv}\cup E_Y$.

\subparagraph*{Finishing the construction of $G$}

Recall that $\ca R$ is the set of all roles. Before we continue, we introduce the following family of subsets of $\ca R$.
\[
 \ca F =\big\{\{r\}\sep r\in\ca R \setminus\{A_1\}\big\}
 \cup\big\{\{A_2,B\}: B\in\ca B^0\big\}\cup\{\ca R\}.
\]

Now we define a superset $U$ of $V(H)$: $V(G)$ will consist of $8 \cdot 92 + 1 = 737$ copies of $U$.
Let $U = V(H) \cup \{s_r \sep r \in \ca R\} \cup \{t_f \sep f \in \ca F\}$, and let $V(G) = U \times [737]$.
In the remainder of this section, we define the edge set of the graph $G$.

For every $u \in U$, we define its \emph{layer} $\lambda(u)$ as follows.
\[
\lambda(u) =
\begin{cases}
  1 & \text{if } u = s_r,\;\; r \in \ca R,\\
  2 & \text{if } u \in V(H),\\
  3 & \text{if } u = t_f,\;\; f \in \ca F \setminus \{\ca R\},\\
  4 & \text{if } u = t_{\ca R}.
\end{cases}
\]
For $r\in\ca R$ and $f\in\ca F$, we set
\[
  \rho(s_r)=r,\qquad R(s_r)=\emptyset,\qquad
  \rho(t_f)=A_1,\qquad R(t_f)=f.
\]
We define a strict partial order $\prec_G$ on $V(G)$ by
\[
 (x,c)\prec_G(y,d) \quad\Longleftrightarrow\quad
 c<d \ \text{or}\ (c=d\ \text{and}\ \lambda(x)<\lambda(y)).
\]
Observe that two distinct vertices are incomparable precisely when they belong to the same layer of the same copy.

We include the edges of $H$ in every copy. For two vertices in different
copies or in different layers of the same copy, we join them according to the roles. Formally, we define
\[
 E(G)=\{(x,c)(y,c)\mid c\in[737],\,xy\in E(H)\}\cup\{(x,c)(y,d)\mid (x,c)\prec_G(y,d),\,\rho(x)\in R(y)\}.
\]

\begin{observation}
The graph $G$ has $737(70n+m+192)$ vertices and can be constructed in polynomial time.
\end{observation}
\begin{proof}
The group $X_0$ has $20$ vertices. Each of $X_1,\ldots,X_n$ has $30$
vertices plus one whenever its index is divisible by $b$.
The $n$ groups $Y_i$ have $15$ vertices each, and the
$\sum_{i=1}^{3m}a_i=n$ groups $Z^i_j$ have $25$ vertices each.
Hence, $|V(H)|=20+30n+m+15n+25n=70n+m+20$.
Each copy of $U$ contains another $|\ca R|=79$ vertices $s_r$
and $|\ca F|=78+14+1=93$ vertices $t_f$, giving the claimed count.
Since the input is unary, $n=\sum_{i=1}^{3m}a_i$ is at most the input length.
Therefore, $G$ can be constructed in polynomial time.
\end{proof}

\subsection{From a partition to a $92$-expression}\label{sub:p-to-e}

Let $\ca P$ be a partition of $[3m]$ into triples such that for every
$\{i,j,k\}\in\ca P$, we have $a_i+a_j+a_k=b$.
Our goal is to construct a $92$-expression $\ca E$ for $G$.

\subparagraph*{Order of construction}

First, we will partition $V(G)$ into several \emph{batches}: each batch will be constructed in a subexpression of $\ca E$.
The batches will be ordered and the order will be used to combine the subexpressions.

The batches will look the same in every copy of $U$, so we first define a partition of $U$.
Order the indices in $[3m]$ so that the three members of each triple
in $\ca P$ occur consecutively. For each index $i$ in this order,
list the groups $Z^i_1,\ldots,Z^i_{a_i}$ in order of increasing subscript.
Denote the resulting sequence of $\sum_{i=1}^{3m}a_i=n$ groups by
$\alpha_1,\ldots,\alpha_n$.

Let $\ca Q$ be the following ordered partition of $U$ into $2n+95$ parts. Observe that the $X$- and $Y$-groups are ordered as in Equation~\eqref{eq:order}.
\begin{enumerate}
\item The first part is $\{s_r\sep r \in \ca R\}$.
\item The second part is $X_0$.
\item For $j=1,\ldots,n$ in turn, we define two consecutive parts.
Part $2j+1$ is $Y_j\cup\alpha_j$ and part $2j+2$ is $X_j$.
\item The following $92$ parts are singletons $\{t_f\}$ for
$f\in\ca F\setminus\{\ca R\}$ in any fixed order.
\item The last part is $\{t_{\ca R}\}$.
\end{enumerate}

For each $c\in[737]$ and $Q\in\ca Q$, let $D_{c,Q}=Q\times\{c\}$ be a batch.
Observe that the batches partition $V(G)$.
We order them lexicographically by $(c,Q)$, using the natural order on $[737]$ and the above-defined order on $\ca Q$.

\subparagraph*{Expression for a batch}

For each batch $D_{c,Q}$, we construct a separate $92$-expression $\ca E_{c,Q}$ for $G[D_{c,Q}]$.
The expression will depend only on $Q$, so we suppress the copy index $c$.
We use the $79$ roles in $\ca R$ as names for $79$ distinct colors,
called \emph{base colors}. The remaining $13$ colors are
\[
  \tau_0^1,\ldots,\tau_0^5,\quad \tau_1^1,\ldots,\tau_1^5,\quad
  \delta_0,\quad \delta_1,\quad \gamma.
\]
For each $v \in Q$, we define a color $\chi(v)$ as follows, see also Figure~\ref{fig:releases}. 
\begin{itemize}
\item For $r \in \ca R$, we define $\chi(s_r) = r$.
\item For $W \in \ca G$ and $B \in \ca B(W)$, we define $\chi(v_W^B) = B$.
\item For $f \in \ca F$, we define $\chi(t_f) = \gamma$.
\item For $i \in [0,n]$, we define $\chi(u_{X_i}) = \delta_{(i+1)\bmod 2}$ and
$\chi(w_i^j) = \tau_{(i+1)\bmod 2}^j$ for each $j \in [5]$.
\item For $i \in [n]$ and $j \in [5]$, we define
$\chi(x_i^j) = \tau_{i\bmod 2}^j$ and $\chi(y_i^j) = C_{i\bmod 2}^j$.
\item For $i \in \{b,2b,\ldots,mb\}$, we define $\chi(z_i) = \delta_{i\bmod 2}$.
\item For $i \in [n]$, we define $\chi(u_{Y_i}) = \gamma$.
\item For $i \in [3m]$ and $j \in [a_i]$, we define
$\chi(u_{Z^i_j}) = \delta_{j\bmod 2}$. For each $k \in [5]$, we define
$\chi(z^i_{j,k}) = \tau_{j\bmod 2}^k$ and $\chi(z^i_{j,k+5}) = \tau_{(j+1)\bmod 2}^k$.
\end{itemize}

Observe that within each batch, every vertex has a distinct color.
In particular, the two groups in $Y_j\cup\alpha_j$ use disjoint
sets of colors for their $v$-vertices, namely $\ca B^1$ and $\ca B^2$.
Hence, we create each vertex $v$ directly in color $\chi(v)$, take the
disjoint union, and join the two endpoint colors of each edge of
$G[D_{c,Q}]$.
Since the colors are pairwise distinct, each join adds exactly one edge.

\begin{figure}[p]
\centering
\resizebox{1\linewidth}{!}{
\ifdefined\usetikzlibrary\else
  \documentclass[tikz,border=4pt]{standalone}
  \usepackage{amsmath,amssymb}
  \newcommand{\ClassesStandalone}{}
  \begin{document}
\fi
\begin{tikzpicture}[x=1cm,y=-1cm,font=\small,
 every node/.style={text=ink},
 point/.style={circle,draw=ink,fill=white,line width=.7pt,inner sep=0pt,minimum size=5.5pt}]
\definecolor{ink}{HTML}{20354B}
\definecolor{sky}{HTML}{3984C3}
\definecolor{amber}{HTML}{B66A09}
\definecolor{mint}{HTML}{198269}
\definecolor{lilac}{HTML}{9561B4}
\newcommand{\extraGap}{10mm} 
\begin{scope}[xshift=-\extraGap]
\tikzset{batch/.style={draw=ink!45,fill=ink!4,rounded corners=3pt,
 minimum width=2.58cm,minimum height=.85cm,inner sep=2pt},
 nextbatch/.style={->,>=stealth,draw=ink!80,line width=.7pt}}
\node[batch] (first) at (-2,1.96) {$\{s_r:r\in\mathcal R\}$};
\node[batch] (fifth) at (-2,4.75) {$Y_5\cup Z^3_1$};
\node[batch] (closefive) at (-2,6.83) {$X_5$};
\node[batch] (sixth) at (-2,8.91) {$Y_6\cup Z^3_2$};
\node[batch] (closesix) at (-2,10.99) {$X_6$};
\node[batch] (probe) at (-2,13.88) {$\{t_f\}$};
\foreach \a/\b in {first/fifth,closesix/probe}
 \draw[nextbatch] (\a)--node[midway,fill=white,inner sep=2pt] {$\vdots$} (\b);
\foreach \a/\b in {fifth/closefive,closefive/sixth,sixth/closesix}
 \draw[nextbatch] (\a)--(\b);
\end{scope}
\draw[ink!20,xshift={-0.5*\extraGap}] (-.36,1.5)--(-.36,14.34);
\newcommand{\ColorBox}[6]{%
 \draw[rounded corners=3pt,draw=#4!65,fill=#4!9]
    (#1,#2) rectangle ++(2.62,{#3-#2});
 \draw[#4!40] (#1+#6,#2+.13)--(#1+#6,#3-.13);
 \node[text=#4!75!black] at ({#1+#6/2+1.31*(#1>0)},{(#2+#3)/2})
     {$\boldsymbol{#5}$};}
\newcommand{\ExtraBox}[4]{\ColorBox{0}{#1}{#2}{#3}{#4}{.92}}
\newcommand{\BaseBox}[3]{\ColorBox{5.62}{#1}{#2}{mint}{#3}{1.70}}
\ExtraBox{1.5}{3.92}{amber}{\gamma}
\ExtraBox{4.15}{5.76}{sky}{\delta_1}
\ExtraBox{5.99}{7.6}{sky}{\delta_0}
\ExtraBox{7.83}{9.44}{lilac}{\tau^1_1}
\ExtraBox{9.67}{12.05}{lilac}{\tau^1_0}
\BaseBox{1.5}{3.1}{A_2}
\BaseBox{3.33}{4.94}{A_1}
\BaseBox{5.17}{6.78}{A_3}
\BaseBox{7.01}{8.62}{C^6_0}
\BaseBox{8.85}{9.55}{C^1_1}
\BaseBox{9.78}{12.9}{C^1_0}
\newcommand{\Transfer}[4]{%
 \node[point] (fromV) at (2.32,#2) {};
 \node[anchor=east] at (2.15,#2) {$#1$};
 \node[point] (toV) at (5.92,#3) {};
 \node[anchor=west] at (6.09,#3) {$#1$};
 \draw[->,>=stealth,draw=ink,line width=.8pt] (fromV) --
 node[midway,fill=white,inner xsep=5pt,inner ysep=1pt] {$#4$} (toV);}
\Transfer{u_{Y_5}}{1.95}{1.95}{\textcolor{red}{X_5}}
\Transfer{u_{Y_6}}{2.71}{2.71}{\textcolor{red}{X_6}}
\Transfer{t_f}{3.61}{3.61}{\{t_f\}}
\Transfer{u_{X_6}}{4.55}{4.55}{X_6}
\Transfer{u_{Z^3_1}}{5.46}{5.46}{\textcolor{red}{Y_6\cup Z^3_2}}
\Transfer{u_{Z^3_2}}{6.38}{6.38}{Y_6\cup Z^3_2}
\Transfer{z_6}{7.3}{7.3}{X_6}
\Transfer{z^3_{2,6}}{8.23}{8.23}{Y_6\cup Z^3_2}
\Transfer{w_6^1}{9.12}{9.12}{X_6}
\Transfer{w_5^1}{10.18}{10.18}{\textcolor{red}{X_6}}
\Transfer{z^3_{2,1}}{10.95}{10.95}{\textcolor{red}{X_6}}
\Transfer{x_6^1}{11.72}{11.72}{X_6}
\node[point] at (5.92,12.49) {};
\node[anchor=west] at (6.09,12.49) {$y_6^1$};
\BaseBox{13.05}{14.34}{B^1_1}
\node[point] at (5.92,13.34) {};
\node[anchor=west] at (6.09,13.34) {$s_{B^1_1}$};
\node[point] at (5.92,13.99) {};
\node[anchor=west] at (6.09,13.99) {$v_{Y_6}^{B^1_1}$};
\end{tikzpicture}%
\ifdefined\ClassesStandalone\end{document}\fi}
\caption{An illustration of the construction of $\ca E$ for one
$c\in[737]$. We take $m=1$, $b=n=6$, $a_1=a_2=a_3=2$, and the item
order $1,2,3$.
\textbf{Left:} selected batches in the order of construction.
\textbf{Right:} releases of selected vertices. Each rectangle
represents a color. The two columns represent extra colors and
base colors, respectively. Vertices in the same rectangle may
have its color at different times.
Each arrow points from the initial color $\chi(v)$ to the role
$\rho(v)$ and is labeled with the batch in which $v$ is released.
The label is red if $v$ is released in a later batch than the one
in which it is introduced.
Vertices created in their base colors appear only once.}\label{fig:releases}
\end{figure}
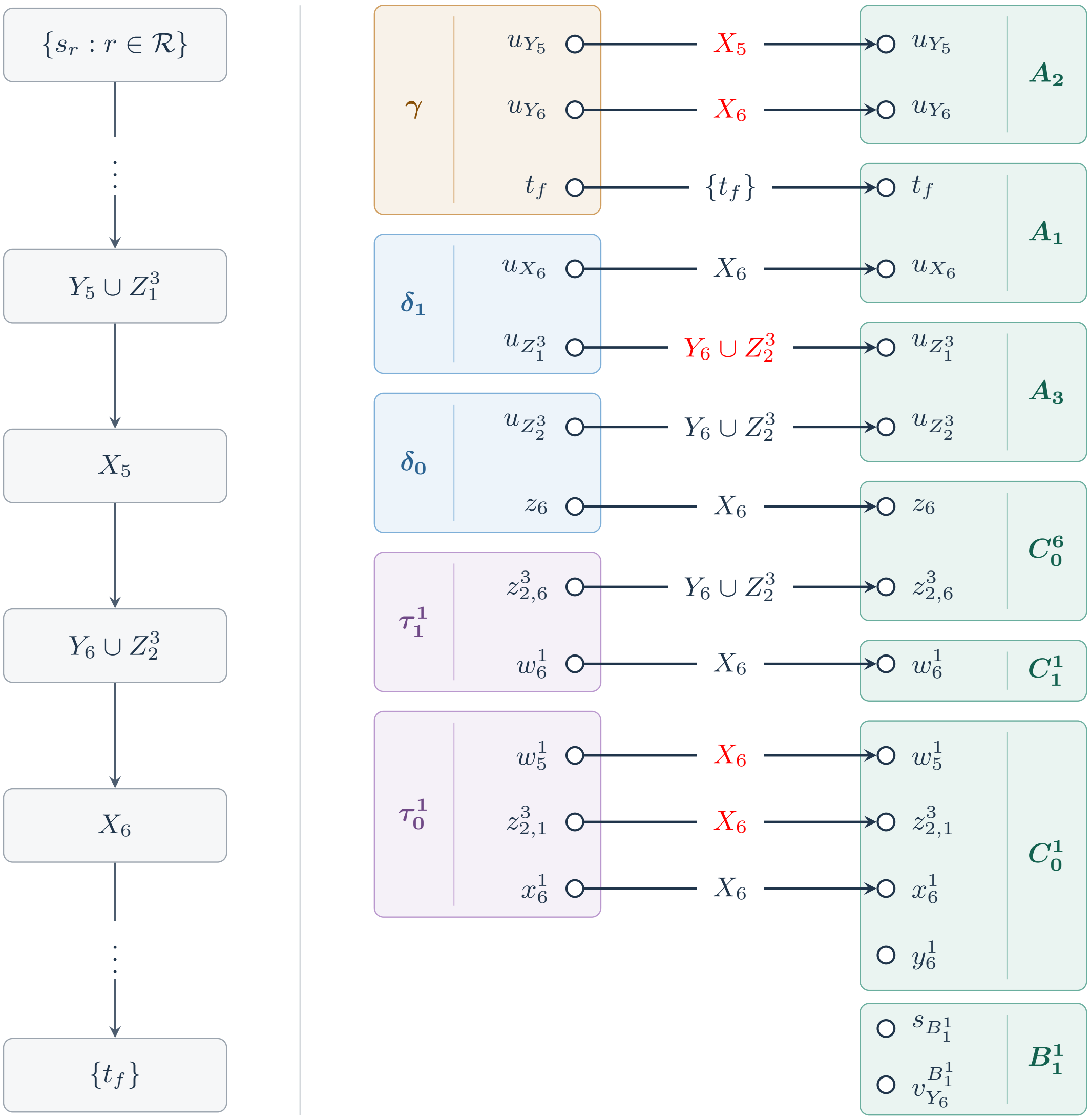

\subparagraph*{Combining the expressions}

Now we show how the expressions for individual batches are combined.
We start with the expression for the first batch. For each subsequent
batch $D_{c,Q}$ in the order defined above, we replace the expression $\ca E'$ constructed
so far by
\[
  \Phi_{c,Q}(\ca E' \oplus \ca E_{c,Q}),
\]
where $\oplus$ denotes disjoint union and $\Phi_{c,Q}$ is a sequence
of joins and recolorings specified below. 
In other words, each union used to combine batches has the
entire preceding expression as its left child and the expression for
one batch as its right child.

For each subexpression $\mathcal D$ of $\ca E$, let $V_{\mathcal D}$ be the
vertex set of the colored graph obtained by evaluating $\mathcal D$, and
let $\chi_{\mathcal D}$ be its coloring. In particular,
$\chi_{\ca E_{c,Q}}((v,c))=\chi(v)$ for every $v\in Q$ and $c \in [737]$.
We write $\rho((v,c))=\rho(v)$ for the role of a vertex in a copy.
We will maintain the following invariant.

\begin{invariant}\label{invariant}
For every subexpression $\mathcal D$ of $\ca E$ and all
$x,y\in V_{\mathcal D}$, the following properties hold.
\begin{enumerate}
\item If $\chi_{\mathcal D}(x)=\chi_{\mathcal D}(y)$, then $\rho(x)=\rho(y)$.
\item If $\chi_{\mathcal D}(x)\in\ca R$, then $\chi_{\mathcal D}(x)=\rho(x)$.
\item If $\mathcal D$ is the expression obtained after processing
the last batch of a copy $c \in [737]$, including all operations in
$\Phi_{c,\{t_{\ca R}\}}$, then $\chi_{\mathcal D}(x)=\rho(x)$.\label{inv:3}
\end{enumerate}
\end{invariant}

In particular, at the union $\ca E'\oplus\ca E_{c,Q}$, if a vertex
$x$ of the left child and a vertex $(v,c)$ of the right child satisfy
$\chi_{\ca E'}(x)=\chi(v)$, then $\rho(x)=\rho(v)$.
This condition applies at the union itself, before the first operation
of $\Phi_{c,Q}$.

We \emph{release} an occupied color outside $\ca R$ by recoloring
its entire class to the common role guaranteed by Invariant~\ref{invariant}.
The released color is then free for reuse.
In fact, all recoloring operations in $\ca E$ will be releases.

\subparagraph*{Operations after merging batches}

We again suppress the copy index $c$ and list the operations of $\Phi_{c,Q}$
in order. If $\mathcal D$ is the operand of the next operation, joining
$x$ to a color means joining $\chi_{\mathcal D}(x)$ to that color, and
releasing $x$ means releasing $\chi_{\mathcal D}(x)$.
The releases are also illustrated in Figure~\ref{fig:releases}.

\begin{enumerate}
\item For the batch of all $s_r$, we perform no operations.

\item For the batch $X_0$, join $u_{X_0}$ to each color in $R(u_{X_0})$ and
release it. Join each $w_0^k$, $k\in[5]$, to $A_2$.

\item For the batch $Y_i\cup\alpha_i$, write $\alpha_i=Z^j_k$.
Join $u_{Y_i}$ to each color in $R(u_{Y_i})$ and $u_{\alpha_i}$
to each color in $R(u_{\alpha_i})$.
If $k>1$, join the colors of $u_{\alpha_{i-1}}$ and $u_{\alpha_i}$
and release $u_{\alpha_{i-1}}$. If $k=a_j$, release $u_{\alpha_i}$.

Join all ten $\tau$-colors to $A_2$. Release the colors of
$z^j_{k,6},\ldots,z^j_{k,10}$. Keep the other five $\tau$-colors
and the color $\gamma$ of $u_{Y_i}$ until the next batch.

\item For the batch $X_i$ with $i\in[n]$, join $u_{X_i}$ to each color in
$R(u_{X_i})$ and release it. For each $k\in[5]$, join $x_i^k$ to
$A_2$ and join $u_{Y_i}$ to the base color of $y_i^k$.
Then release the five colors of $x_i^1,\ldots,x_i^5$ and release
$u_{Y_i}$.

Now join each $w_i^k$, $k\in[5]$, to $A_2$. If $b$ divides $i$,
also join $z_i$ to $A_2$ and release it. If $i=n$, release the
five colors of $w_n^1,\ldots,w_n^5$.

\item For the batch $\{t_f\}$ with $f \in \ca F$, join $t_f$ to every color in $f$
and release it.
\end{enumerate}

We have finished the construction of $\ca E$.
Now we prove the following lemma, which is necessary for the construction to be valid (without it, releasing a color is undefined).

\begin{lemma}
Invariant~\ref{invariant} holds for every subexpression $\ca D$ of $\ca E$.
\end{lemma}
\begin{proof}
We proceed by structural induction.
Let $\ca D$ be a subexpression of $\ca E$.
If $\ca D$ is a subexpression of $\ca E_{c, Q}$ for some batch $D_{c, Q}$, then the invariant holds since
the colors are pairwise distinct and $\chi(v)=\rho(v)$ whenever
$\chi(v)\in\ca R$.
Clearly, adding edges preserves the first two properties of the invariant. Moreover, by the first property, every release is well-defined, and it preserves both properties.
To verify the first two properties, it remains to consider a union
$\ca D=\ca E'\oplus\ca E_{c,Q}$. The second property follows from
the induction hypothesis since the union preserves the colors of
both operands.
For the first property, let $x,y\in V_{\ca D}$ satisfy
$\zeta=\chi_{\ca D}(x)=\chi_{\ca D}(y)$. If $\zeta\in\ca R$,
the second property gives $\rho(x)=\zeta=\rho(y)$. If $x$ and $y$
belong to the same operand, the claim follows from the induction
hypothesis. Hence, we may assume that $\zeta\notin\ca R$ and,
by symmetry, that $x\in V_{\ca E'}$ and $y\in D_{c,Q}$.
If $c>1$, all vertices of earlier copies have base colors by
property~\ref{inv:3} of Invariant~\ref{invariant} applied to copy $c-1$,
and no operation changes a base color.
Hence, we may assume that both $x$ and $y$ belong to the ``current'' copy $c$.
From now on, we suppress the copy index $c$.

First, suppose that $\zeta=\gamma$. In this case, $x$ is either
$t_f$ for some $f\in\ca F$ or $u_{Y_i}$ for some $i\in[n]$.
However, $t_f$ is released immediately after joining it to the colors in $f$, which happens in $\ca E'$.
Moreover, $u_{Y_i}$ is introduced in the batch $Y_i \cup \alpha_i$ and released when processing the following batch $X_i$, which means $Q = X_i$.
However, $X_i$ contains no vertex of color $\gamma$.
In both cases, we obtain a contradiction.

Second, suppose that $\zeta \in\{\delta_0,\delta_1\}$.
Since we release $u_{X_i}$ and $z_i$ in the batches in which they
are introduced, we have $x=u_{\alpha_i}$ for some $i\in[n]$.
Let $\alpha_i=Z^j_k$ and observe that the difference
$i-k$ is the sum of the sizes of the items preceding item $j$.
Since all these sizes are even, $i$ and $k$ have the same parity.
If $k=a_j$, we release $x$ in its own batch.
Hence, $k<a_j$, and we release $x$ when processing
$Y_{i+1}\cup\alpha_{i+1}$. Thus $Q$ is either $X_i$ or
$Y_{i+1}\cup\alpha_{i+1}$.
Each triple of $\ca P$ contributes exactly $b$ consecutive groups
to the sequence $\alpha_1,\ldots,\alpha_n$. Hence, if $b$ divides
$i$, then $\alpha_i$ is the last group of an item, contradicting
$k<a_j$. It follows that $X_i$ contains no vertex $z_i$.
The only vertices of the two possible batches with colors in
$\{\delta_0,\delta_1\}$ are therefore $u_{X_i}$ and
$u_{\alpha_{i+1}}$. Both have color $\delta_{(i+1)\bmod 2}$,
whereas $x$ has color $\delta_{i\bmod 2}$, a contradiction.

Finally, suppose that $\chi_{\ca D}(x)$ is a $\tau$-color.
We release every $x$-vertex and the last five $z$-vertices of each
$\alpha_i$ in their own batches. We also release every $w_n^k$ in
$X_n$. Hence, for some $i\in[n]$ and $k\in[5]$, $x$ is either
$w_{i-1}^k$ or the $k$-th $z$-vertex of $\alpha_i$ (ordered by the
second subscript). By the parity observation, both have color
$\tau_{i\bmod 2}^k$ and role $C^k_{i\bmod 2}$.
We release this color when processing $X_i$. Hence, if
$Q=Y_i\cup\alpha_i$, then $x=w_{i-1}^k$ and $y$ is the $k$-th
$z$-vertex of $\alpha_i$.
The only other possibility is $Q=X_i$. In this case, $y=x_i^k$.
In $\ca E'$, the color class of $\tau_{i\bmod 2}^k$ consists of
$w_{i-1}^k$ and the $k$-th $z$-vertex of $\alpha_i$, so $x$ can be
either of these two vertices. Both have the same role $C^k_{i\bmod 2}$
as $x_i^k$.
Thus $\rho(x)=\rho(y)$ in both cases.

It remains to verify the third property. Since $\alpha_n$ is the
last group of an item, we release $u_{\alpha_n}$ in its own batch.
Since $b$ divides $n$, the batch $X_n$ contains $z_n$.
When processing this batch, we release $u_{X_n}$, $u_{Y_n}$ and
$z_n$, whose colors are $\delta_{(n+1)\bmod 2}$, $\gamma$ and
$\delta_{n\bmod 2}$, respectively. For each $k\in[5]$, releasing
$x_n^k$ also releases $w_{n-1}^k$ and the $k$-th $z$-vertex of
$\alpha_n$, since all three have color $\tau_{n\bmod 2}^k$.
Finally, releasing the five vertices $w_n^k$ frees the remaining
five colors $\tau_{(n+1)\bmod 2}^k$. Thus all thirteen colors
outside $\ca R$ are free after processing $X_n$.
Each subsequent singleton batch introduces a vertex $t_f$ which we
release to $A_1$ in the same step. Hence, after processing
$\{t_{\ca R}\}$, every vertex has its role as its color by the
second property.
\end{proof}

Finally, we need to verify that the desired graph $G$ is indeed constructed.

\begin{lemma}
The value of $\ca E$ is a coloring of $G$.
\end{lemma}
\begin{proof}
We show that the edges added by $\ca E$ are precisely the edges of
$G$. Fix a copy $c\in[737]$ and suppress its index. Let $D$ consist
of the vertices of all earlier copies and the vertices $s_r$ of
copy $c$. By Invariant~\ref{invariant}, all vertices of earlier
copies have their base colors. We add the vertices $s_r$ in their
base colors without adding any edges, as required by $R(s_r)=\emptyset$.

Consider a vertex $x$ of the copy of $H$ under construction.
We claim that its neighbors in $D$ are precisely the vertices $y\in D$
with $\rho(y)\in R(x)$. Indeed, each $u_W$ is joined to the base
colors in $R(u_W)$, and each $w$-, $x$- and $z$-vertex is joined
to $A_2$. Whenever a $\tau$-color is joined to $A_2$, every vertex
of that color is a $w$-, $x$- or $z$-vertex and hence has
$R$-set $\{A_2\}$. The $v$- and $y$-vertices have empty
$R$-sets and start in their base colors. Since every join in every
$\Phi_{c,Q}$ involves a color outside $\ca R$, no such join adds
an edge between two vertices whose colors both belong to $\ca R$.
This proves the claim.

We next consider the edges within this copy of $H$. Each group
lies entirely in one batch, so the batch expressions supply all
edges of $E_v$. For $\alpha_i=Z^j_k$ with $k>1$, we have
$\alpha_{i-1}=Z^j_{k-1}$. The colors of $u_{\alpha_{i-1}}$ and
$u_{\alpha_i}$ are distinct and each occurs on just one vertex
when we join them. These joins therefore give precisely $E_Z$.

Consider the joins of $u_W$ to colors in
$R(u_W)\cap\bigcup_{i=0}^3\ca B^i$. Each $v_{W'}^B$ has color $B$
throughout the construction. For $X$- and $Y$-groups $W,W'$,
the vertex $v_{W'}^B$ is present at the time of these joins if and
only if $W'\prec W$ or $W'=W$. The latter case contributes no edge
since $\ca B(W)\cap R(u_W)=\emptyset$.
The only $X$- or $Y$-group $W$ for which $R(u_W)$ intersects
$\ca B^2$ is $X_0$, which precedes every $Z$-group in the batch
order. Conversely, for every $Z$-group $W$ we have $R(u_W)=\ca B^3$,
and the only group with $v$-vertices of these roles is $X_n$,
which comes last among the groups. Hence these joins give precisely
$E_{uv}$ within this copy of $H$.

It remains to check $E_Y$. Fix $i\in[n]$. When we join $u_{Y_i}$
to all colors in $\ca C$, the only vertices of earlier batches in
this copy of $H$ whose roles belong to $\ca C$ and whose colors
differ from their roles are the five vertices $w_{i-1}^k$,
$k\in[5]$. The batch expression for $Y_i\cup\alpha_i$ supplies the
ten edges from $u_{Y_i}$ to the $z$-vertices of $\alpha_i$.
When processing $X_i$, we join $u_{Y_i}$ to the base color of
$y_i^k$ for each $k\in[5]$. At this point $w_{i-1}^k$ and $x_i^k$
still have color $\tau_{i\bmod 2}^k$, so neither becomes adjacent
to $u_{Y_i}$. Every other vertex of this copy with the same color
as $y_i^k$ was already in that color class when we joined $u_{Y_i}$
to all colors in $\ca C$. Hence the only new edge added by this
join is $u_{Y_i}y_i^k$. We then release $u_{Y_i}$ to $A_2$ before joining
the vertices $w_i^k$ and, if present, $z_i$ to $A_2$.
Every subsequent $w$-, $x$- and $z$-vertex in this copy is joined
to $A_2$, whereas each subsequent $y$-vertex starts in its base
color. Thus the neighbors of $u_{Y_i}$ with roles in $\ca C$
within this copy of $H$ are exactly the vertices of $T_i$.

Finally, when we introduce $t_f$, every preceding vertex has its
base color. Hence the joins to the colors in $f$ make $t_f$
adjacent to precisely the preceding vertices whose roles belong
to $f$. For $f\ne\ca R$ we have $A_1\notin f$, so these joins
create no edges within layer~$3$. The last vertex $t_{\ca R}$
is adjacent to every preceding vertex. This accounts for all
edges of $G$ and completes the proof.
\end{proof}

\subsection{From a $92$-expression to a partition}\label{sub:e-to-p}

Let $\ca E$ be a $92$-expression for $G$. Our goal is to construct
a partition $\ca P$ of $[3m]$ into triples such that for every
$\{i,j,k\}\in\ca P$, we have $a_i+a_j+a_k=b$.
In Section~\ref{sub:p-to-e}, we chose a sequence $\alpha_1,\ldots,\alpha_n$
of the $Z$-groups based on $\ca P$, and used it to construct a $92$-expression.
Here we recover an ordering of the $Z$-groups from $\ca E$.
We then divide this ordering into $m$ consecutive intervals of length $b$
and show that all groups corresponding to each input integer belong to a single interval.

We cannot assume that $\ca E$ constructs the copies of $U$ in order,
or even that it constructs the vertices of a group together.
We view $\ca E$ as a tree and identify the nodes of the tree with the
corresponding subexpressions. For each subexpression $\ca D$, let
$V_{\ca D}$ and $\chi_{\ca D}$ denote the vertex set and the coloring
of its value, respectively.
We start with a basic observation, which follows immediately from the definition of clique-width.

\begin{observation}\label{obs:trivial}
Let $\ca D$ be a subexpression of $\ca E$.
If two vertices of $V_{\ca D}$ have the same color in $\ca D$,
then they have the same neighborhood in $V(G)\setminus V_{\ca D}$.
Consequently, at most $92$ vertices of $V_{\ca D}$ can have pairwise
distinct neighborhoods in $V(G)\setminus V_{\ca D}$.
\end{observation}

For $c\in[737]$, write $U_c=U\times\{c\}$. We say that $U_c$ is
\emph{complete} at $\ca D$ if $U_c\subseteq V_{\ca D}$, and
\emph{outside} $\ca D$ if $U_c\cap V_{\ca D}=\emptyset$.
Otherwise, we say that $U_c$ is \emph{split} at $\ca D$.
These three terms refer only to the presence of vertices, i.e., even when $U_c$ is complete, some edges of $G[U_c]$ may still be missing.
Now we prove that only a few copies of $U$ may be split.

\begin{lemma}\label{lem:split}
At most $2\cdot 92 = 184$ copies of $U$ are split at any
subexpression of $\ca E$.
\end{lemma}
\begin{proof}
By construction of $G$, for every $x\in U\setminus\{t_{\ca R}\}$ and all
$c,d\in[737]$, we have
\[
  (x,c)(t_{\ca R},d)\in E(G) \quad\Longleftrightarrow\quad c\le d.
\]
Indeed, if $c\le d$, then $(x,c)\prec_G(t_{\ca R},d)$ and
$R(t_{\ca R})=\ca R$. If $c>d$, then $(t_{\ca R},d)\prec_G(x,c)$
and $\rho(t_{\ca R})=A_1\notin R(x)$, since $t_{\ca R}$ is the
only vertex of $U$ whose $R$-set contains $A_1$.

Let $\ca D$ be a subexpression of $\ca E$. For each copy $U_c$ split at $\ca D$,
choose $x_c\in U\setminus\{t_{\ca R}\}$ so that exactly one of
$(x_c,c)$ and $(t_{\ca R},c)$ belongs to $V_{\ca D}$.
We distinguish two cases.
\begin{itemize}
\item First, consider the copies for which $(t_{\ca R},c)\in V_{\ca D}$.
For any two such copies with indices $c<d$, the vertex $(x_d,d)$
outside $V_{\ca D}$ is adjacent to $(t_{\ca R},d)$ and nonadjacent
to $(t_{\ca R},c)$. Hence the vertices $(t_{\ca R},c)$ in these
copies have pairwise distinct colors in $\ca D$.
\item Second, consider the copies for which $(t_{\ca R},c)\notin V_{\ca D}$.
For any two such copies with indices $c<d$, the vertex $(t_{\ca R},c)$
outside $V_{\ca D}$ is adjacent to $(x_c,c)$ and nonadjacent to
$(x_d,d)$. Hence the vertices $(x_c,c)$ in these copies have
pairwise distinct colors in $\ca D$.
\end{itemize}
By Observation~\ref{obs:trivial}, each case accounts for at most $92$ copies, proving the lemma.
\end{proof}

\begin{lemma}\label{lem:single-path}
~
\begin{enumerate}[(a)]
\item\label{it:copy-order} If $U_d$ is complete at a subexpression $\ca D$ of $\ca E$,
then no copy $U_c$ with $c<d$ is outside $\ca D$.
\item\label{it:single-path} All subexpressions of $\ca E$ at which at least one copy
is complete lie on a single path to the root in $\ca E$.
\end{enumerate}
\end{lemma}
\begin{proof}
For~(\ref{it:copy-order}), suppose that $U_d$ is complete at $\ca D$
and let $c<d$. For every $f\in\ca F$ and
$r\in\ca R$, the vertex $(t_f,d)$ is adjacent to $(s_r,c)$ if and
only if $r\in f$. If $U_c$ were outside $\ca D$, then the
$|\ca F|=93$ vertices $(t_f,d)$ would have pairwise distinct
neighborhoods outside $V_{\ca D}$, a contradiction with Observation~\ref{obs:trivial}.

For~(\ref{it:single-path}), suppose that two incomparable nodes
each contain a complete copy. Their vertex sets are disjoint,
so the copy with the smaller index would be outside the node
containing the copy with the larger index, contradicting~(\ref{it:copy-order}).
\end{proof}

Now we find two subexpressions with properties we will need.
An \emph{ancestor} of a node $\nu$ in a tree is a node on the path from $\nu$ to the root ($\nu$ is not its own ancestor).

\begin{lemma}\label{lem:find-two}
There are subexpressions $\ca D_0$ and $\ca D_1$ of $\ca E$ such that $\ca D_1$ is an ancestor of $\ca D_0$, and indices $c_1<c_2<c_3$ such that
\[
 U_{c_1}\subseteq V_{\ca D_0},\qquad
 U_{c_2}\subseteq V_{\ca D_1}\setminus V_{\ca D_0},\qquad
 U_{c_3}\cap V_{\ca D_1}=\emptyset.
\]
\end{lemma}

In other words, as we go from $\ca D_0$ to $\ca D_1$, we will encounter all
vertices of $U_{c_2}$. The vertices of $U_{c_1}$ will be present
from the start and those of $U_{c_3}$ will still be absent at the end.

\begin{proof}
Consider the path given by Lemma~\ref{lem:single-path}(\ref{it:single-path}).
Let $\ca D_0$ be the lowest node on this path at which a copy is
complete. This node is a union, since a leaf contains only one vertex
and a unary operation preserves the vertex set. Every copy complete
at $\ca D_0$ is split at both children, since neither child contains
a complete copy. By Lemma~\ref{lem:split}, at most $\beta := 184$ copies are
complete at $\ca D_0$.

Now go from $\ca D_0$ towards the root. At each union, the child
outside this path contains no complete copy. Thus each copy that
becomes complete at this union was split at the child on the path.
By Lemma~\ref{lem:split}, the number of complete copies increases by at
most $\beta$ at each step.

Let $\ca D_1$ be the first node at which at least $2\beta + 1$ copies
are complete. Such a node exists since all $4 \beta + 1 = 737$ copies are
complete at the root. Clearly, at most $3 \beta$ copies are complete at
$\ca D_1$. We can now choose the three indices $c_1,c_2, c_3$ as follows.
\begin{itemize}
\item Choose any copy $U_{c_1}$ complete at $\ca D_0$.
\item At least $(2\beta+1)-\beta=\beta+1$ copies are complete at
$\ca D_1$ and were not complete at $\ca D_0$. At most $\beta$ of
them were split at $\ca D_0$, so we can choose one, say $U_{c_2}$,
that was outside $\ca D_0$.
\item At most $3\beta$ copies are complete and at most $\beta$ are
split at $\ca D_1$. Hence, we can choose a copy $U_{c_3}$ outside
$\ca D_1$.
\end{itemize}
Applying Lemma~\ref{lem:single-path}(\ref{it:copy-order}) at $\ca D_0$ gives $c_1<c_2$, and
applying it at $\ca D_1$ gives $c_2<c_3$. This proves the lemma.
\end{proof}

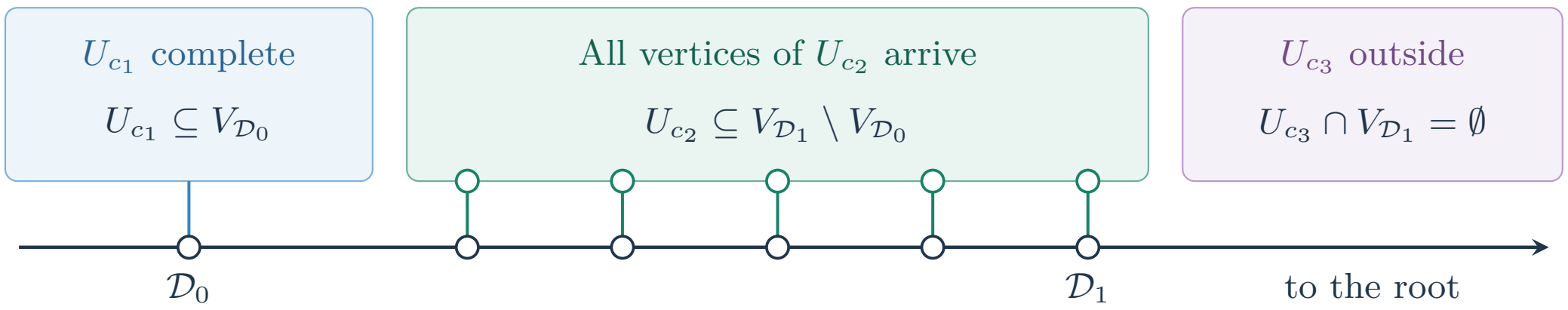
\begin{figure}[ht]
\centering
\begin{tikzpicture}[font=\small,
  every node/.style={text=ink},
  point/.style={circle,draw=ink,fill=white,line width=.7pt,
    inner sep=0pt,minimum size=5.5pt},
  region/.style={rounded corners=3pt,draw=#1!65,fill=#1!9}]
\definecolor{ink}{HTML}{20354B}
\definecolor{sky}{HTML}{3984C3}
\definecolor{mint}{HTML}{198269}
\definecolor{lilac}{HTML}{9561B4}
\draw[region=sky] (0,.58) rectangle (3.22,2.1);
\draw[region=mint] (3.52,.58) rectangle (10.02,2.1);
\draw[region=lilac] (10.32,.58) rectangle (13.65,2.1);
\node[text=sky!75!black] at (1.61,1.67) {$U_{c_1}$ complete};
\node at (1.61,1.08) {$U_{c_1}\subseteq V_{\ca D_0}$};
\node[text=mint!75!black] at (6.77,1.67) {All vertices of $U_{c_2}$ arrive};
\node at (6.77,1.08) {$U_{c_2}\subseteq V_{\ca D_1}\setminus V_{\ca D_0}$};
\node[text=lilac!75!black] at (11.985,1.67) {$U_{c_3}$ outside};
\node at (11.985,1.08) {$U_{c_3}\cap V_{\ca D_1}=\emptyset$};
\draw[ink,line width=.85pt,->,>=stealth] (.12,0)--(13.53,0);
\draw[sky,line width=.75pt] (1.61,0)--(1.61,.58);
\node[point] at (1.61,0) {};
\node[below=3pt] at (1.61,0) {$\ca D_0$};
\foreach \x in {4.05,5.41,6.77,8.13,9.49}{
  \draw[mint,line width=.75pt] (\x,0)--(\x,.58);
  \node[point,draw=mint] at (\x,.58) {};
  \node[point] at (\x,0) {};}
\node[below=3pt] at (9.49,0) {$\ca D_1$};
\node[below=3pt] at (11.985,0) {to the root};
\end{tikzpicture}
\caption{
An illustration of Lemma~\ref{lem:find-two} depicting the path from $\ca D_0$ to $\ca D_1$ in the expression tree.
Each green branch represents the other operand of a union strictly
above $\ca D_0$ and at or below $\ca D_1$. Together these operands
contain all vertices of $U_{c_2}$, although some may contain only
vertices of other copies.}\label{fig:expression-path}
\end{figure}

Consider the unions on the path from $\ca D_0$ to $\ca D_1$,
excluding $\ca D_0$ and including $\ca D_1$ (see Figure~\ref{fig:expression-path}). We call these unions
\emph{steps} and number them in the order in which we encounter
them on the way to the root. At step $i$, write the union as
$\ca D\oplus\ca D'$, where $\ca D$ is the child on the path,
interchanging the two children if necessary. We say that the vertices
in $V_{\ca D}$ are \emph{old}, the vertices in $V_{\ca D'}$
\emph{arrive} at step $i$, and the vertices outside
$V_{\ca D}\cup V_{\ca D'}$ are \emph{future} vertices.
We write $\chi_i$ for the coloring at the union itself, before any
join or recoloring above it.

At each step, we add precisely the vertices of $V_{\ca D'}$ to
the vertex set of the child on the path. Since joins and recolorings
preserve the vertex set, the sets $V_{\ca D'}$ over all steps
partition $V_{\ca D_1}\setminus V_{\ca D_0}$. In particular, every
vertex of $U_{c_2}$ arrives at exactly one step. 

\begin{observation}\label{obs:arring}
If $x$ is old, $y$ arrives at step $i$, $xy\in E(G)$, and $x',y'\in V_{\ca D}\cup V_{\ca D'}$, then
\begin{equation*}
 \chi_i(x)\ne\chi_i(y)
 \quad\text{and}\quad
 x'y'\in E(G)\ \text{whenever }\
 \chi_i(x')=\chi_i(x),\ \chi_i(y')=\chi_i(y).
\end{equation*}
\end{observation}
\begin{proof}
The vertices $x$ and $y$ cannot have the same color since the edge $xy$ must be added when two distinct colors are joined.
The second part of the observation follows immediately from the definition of clique-width.
\end{proof}

For simplicity, we write $s_r$ for $(s_r,c_1)$, $t_f$ for $(t_f,c_3)$,
and $x$ for $(x,c_2)$ whenever $x\in V(H)$. From now on, we identify
$H$ with the copy of $H$ induced by $V(H)\times\{c_2\}$ in $G$.
Thus each $s_r$ is old
and each $t_f$ is a future vertex at every step under consideration.
Since $c_1<c_2<c_3$, the definition of $E(G)$ gives, for every
$x\in V(H)$, $r\in\ca R$ and $f\in\ca F$,
\[
 s_rx\in E(G)\Leftrightarrow r\in R(x),\quad
 xt_f\in E(G)\Leftrightarrow \rho(x)\in f,\quad
 s_rt_f\in E(G)\Leftrightarrow r\in f.
\]

At step $i$, we call $\chi_i(s_r)$ the \emph{base color} of role
$r\in\ca R$. We call the remaining colors \emph{extra colors}.
Since $\ca E$ may recolor $s_r$, the base color of a role may
change from one step to the next.

\begin{lemma}\label{lem:colors}
~
\begin{enumerate}[(a)]
\item\label{it:base} At every step, any two vertices among the $s$-vertices
and the vertices of $H$ present at that step have distinct colors
if they have distinct roles.
\item\label{it:arrive} Every vertex $x$ of $H$ with $R(x)\ne\emptyset$
has an extra color at the step at which it arrives.
\item\label{it:stay} Once a vertex of $H$ has a base color, it has a
base color at every subsequent step.
\end{enumerate}
\end{lemma}
\begin{proof}
For~(\ref{it:base}), fix a step $i$ and let $x,y$ be two vertices
as in the statement with distinct roles. By symmetry, we may assume
that $r=\rho(x)\ne A_1$. Since $\{r\}\in\ca F$, the future vertex
$t_{\{r\}}$ is adjacent to $x$ and nonadjacent to $y$.
Hence $\chi_i(x)\ne\chi_i(y)$.

For~(\ref{it:arrive}), choose $r\in R(x)$. Since $c_1<c_2$, we have
$s_rx\in E(G)$. At the arrival of $x$, the vertex $s_r$ is old.
By Observation~\ref{obs:arring}, $x$ cannot have the color of $s_r$.
If it had the color of another $s$-vertex, this vertex would have to
be adjacent to $s_r$, whereas the $s$-vertices form an independent set.

For~(\ref{it:stay}), suppose that $\chi_i(x)=\chi_i(s_r)$ for some
$r\in\ca R$. Since every recoloring acts on an entire color class,
we have $\chi_j(x)=\chi_j(s_r)$ at every subsequent step $j$.
Thus $x$ still has the base color of role $r$ at step $j$.
\end{proof}

By Lemma~\ref{lem:colors}(\ref{it:base}), the $79$ base colors are
pairwise distinct at every step, leaving exactly $92-79=13$ extra
colors. Moreover, if a vertex $x$ of $H$ has the color of $s_r$,
then $\rho(x)=r$. Thus the only base color that $x$ can have is
that of its own role.
Observe that Lemma~\ref{lem:colors}(\ref{it:arrive}) applies to every
$u$-, $w$-, $x$- and $z$-vertex of $H$, since each has a nonempty
$R$-set.

We now use the $14$ $v$-vertices of each group to determine
the order in which the groups can arrive.

\begin{observation}\label{obs:base-in-group}
Let $W\in\ca G$ be a group. At every step $i$ at which all vertices of $W$
are present, there is some $B\in\ca B(W)$ such that
$\chi_i(v_W^B)=\chi_i(s_B)$.
\end{observation}
\begin{proof}
The $14$ vertices $v_W^B$, $B\in\ca B(W)$, have pairwise distinct
roles and hence pairwise distinct colors by
Lemma~\ref{lem:colors}(\ref{it:base}). Since there are only $13$
extra colors, at least one of them has the base color of its role.
\end{proof}

\begin{lemma}\label{lem:group-arrival}
For every group $W\in\ca G$, all vertices of $W$ arrive at the same step.
\end{lemma}
\begin{proof}
Let $i$ be the last step at which a vertex of $W$ arrives.
By Observation~\ref{obs:base-in-group}, we can choose $B\in\ca B(W)$
such that $\chi_i(v_W^B)=\chi_i(s_B)$.
By the definition of $E(H)$ (namely $E_v$), $v_W^B$ is adjacent to every other
vertex of $W$. Recall that $R(u_W)\cap\ca B(W)=\emptyset$ and
$R(x)\subseteq\{A_2\}$ for every other vertex $x\in W$.
Thus $s_B$ has no neighbor in $W$.

Suppose that some vertex of $W$ arrived before step $i$.
Then both operands of the union at step $i$ contain a vertex of $W$.
Choose a vertex $x\in W$ in the operand that does not contain $v_W^B$.
One of $x,v_W^B$ is old and the other arrives at step $i$.
Since $xv_W^B\in E(G)$, Observation~\ref{obs:arring} gives
$xs_B\in E(G)$, a contradiction.
\end{proof}

For each group $W\in\ca G$, let $\theta(W)$ be the step at which all
vertices of $W$ arrive, as guaranteed by Lemma~\ref{lem:group-arrival}.
Different groups may arrive at the same step.

\begin{observation}\label{obs:group-order}
Let $W,W'\in\ca G$ be distinct groups such that
$\ca B(W')\subseteq R(u_W)$ and $u_W$ is nonadjacent to every
$v$-vertex of $W'$. Then $\theta(W)<\theta(W')$.
\end{observation}
\begin{proof}
Suppose that $\theta(W')\le\theta(W)$. At step $\theta(W)$, all
vertices of $W'$ are present, so by Observation~\ref{obs:base-in-group}
some $v_{W'}^B$ has the color of $s_B$. Since $B\in R(u_W)$,
the arriving vertex $u_W$ is adjacent to the old vertex $s_B$.
By Observation~\ref{obs:arring}, $u_W$ is also adjacent to
$v_{W'}^B$, a contradiction.
\end{proof}

\begin{lemma}\label{lem:group-order}
The $X$- and $Y$-groups arrive in the order $\prec$ defined in Equation~\eqref{eq:order}, and every
$Z$-group arrives strictly between $X_0$ and $X_n$. More precisely,
\begin{align}
 \theta(X_0)&<\theta(Y_1)<\theta(X_1)<\cdots
              <\theta(Y_n)<\theta(X_n),\label{eq:xy-order}\\
 \theta(X_0)&<\theta(Z^j_k)<\theta(X_n)
                  \qquad (j\in[3m],\ k\in[a_j]).\label{eq:z-order}
\end{align}
\end{lemma}
\begin{proof}
For Equation~\eqref{eq:xy-order}, fix $i\in[n]$. Recall that we have
$\ca B(Y_i)=\ca B^1\subseteq R(u_{X_{i-1}})$ and
$\ca B(X_i)\subseteq R(u_{Y_i})$.
Since $X_{i-1}\prec Y_i\prec X_i$,
the definition of $E(H)$ (namely $E_{uv}$) implies that $u_{X_{i-1}}$ has no
neighbor among the $v$-vertices of $Y_i$ and $u_{Y_i}$ has no
neighbor among the $v$-vertices of $X_i$. Applying
Observation~\ref{obs:group-order} twice gives
$\theta(X_{i-1})<\theta(Y_i)<\theta(X_i)$.

For~\eqref{eq:z-order}, let $W$ be a $Z$-group. We have
$\ca B(W)=\ca B^2\subseteq R(u_{X_0})$ and $\ca B(X_n)=\ca B^3=R(u_W)$.
Since no edge of $E_{uv}$ has an endpoint in a $Z$-group,
Observation~\ref{obs:group-order} applies to the pairs $(X_0,W)$
and $(W,X_n)$. Hence, $\theta(X_0)<\theta(W)<\theta(X_n)$, as desired.
\end{proof}

Suppose that a $Z$-group $W$ satisfies
$\theta(X_{i-1})<\theta(W)\le\theta(X_i)$. Our goal is to show
that $\theta(W)=\theta(Y_i)$. We will do so by finding a $z$-vertex
of $W$ and a $w$-vertex of $X_{i-1}$ that share a color at step
$\theta(W)$ and applying the following observation to $q=u_{Y_i}$.

\begin{observation}\label{obs:distinguish}
Let $x,y$ be vertices present at step $j$ with $\chi_j(x)=\chi_j(y)$.
If a vertex $q$ is adjacent to $y$ and nonadjacent to $x$, then
$q$ is present at step $j$. Moreover, if $y$ arrives at step $j$,
then so does $q$.
\end{observation}
\begin{proof}
If $q$ were a future vertex, the edge $qy$ would have to be added
by a join above the union at step $j$. Since $x$ and $y$ still have
the same color at this join, we would have $qx\in E(G)$.
Thus $q$ is present at step $j$. If $y$ arrives at this step and
$q$ is old, then Observation~\ref{obs:arring} applied to $qy$ again
gives $qx\in E(G)$, a contradiction.
\end{proof}

By Lemma~\ref{lem:colors}, the ten $z$-vertices of $W$ arrive with ten distinct extra colors, and they arrive at the same time by Lemma~\ref{lem:group-arrival}.
Since $10+4>13$, it suffices to show that at least four of the five
$w$-vertices of $X_{i-1}$ still have extra colors at step $\theta(W)$.
We prove this by counting colors at step $\theta(X_i)$.
Recall that for each $k\in[5]$, the vertices $w_{i-1}^k$, $x_i^k$
and $y_i^k$ all have role $C^k_{i\bmod 2}$. Of these three vertices,
only $y_i^k$ is adjacent to $u_{Y_i}$ by the definition of $T_i$.

\begin{lemma}\label{lem:close}
For every $i\in[n]$, the following statements hold.
\begin{enumerate}[(a)]
\item\label{it:close-count} At step $\theta(X_i)$, vertices of $H$
with roles different from $A_3$ use at least $12$ distinct extra
colors. If $b$ divides $i$, they use all $13$ extra colors.
\item\label{it:close-w} For at least four indices $k\in[5]$, the
vertex $w_{i-1}^k$ has an extra color at every step from
$\theta(X_{i-1})$ through $\theta(X_i)$, inclusive.
\end{enumerate}
\end{lemma}
\begin{proof}
For~(\ref{it:close-count}), consider the following $12$ vertices
at step $\theta(X_i)$.
\[
\begin{array}{c|cccc}
 \text{Vertex} & u_{Y_i} & u_{X_i} & x_i^k\ (k\in[5]) & w_i^k\ (k\in[5])\\
 \hline
 \text{Role} & A_2 & A_1 & C^k_{i\bmod 2} & C^k_{(i+1)\bmod 2}
\end{array}
\]
By Equation~\eqref{eq:xy-order}, $u_{Y_i}$ is old. The other $11$ vertices
arrive at this step and have extra colors by
Lemma~\ref{lem:colors}(\ref{it:arrive}).
To see that $u_{Y_i}$ also has an extra color, consider the arriving
vertex $y_i^1$. Since $y_i^1\in T_i$ and $R(y_i^1)=\emptyset$,
it is adjacent to $u_{Y_i}$ and nonadjacent to $s_{A_2}$.
By Observation~\ref{obs:arring}, $u_{Y_i}$ cannot have the color of
$s_{A_2}$, the only base color it could have.

The $12$ roles in the table are pairwise distinct, since $i$ and
$i+1$ have opposite parity. Hence the $12$ colors are pairwise
distinct by Lemma~\ref{lem:colors}(\ref{it:base}). If $b$ divides
$i$, then $z_i$ also arrives at this step. Since $R(z_i)=\{A_2\}$
and $\rho(z_i)=C^6_0$ differs from every role in the table,
$z_i$ uses a thirteenth extra color. None of these vertices has
role $A_3$.

For~(\ref{it:close-w}), suppose that $w_{i-1}^k$ has its base color
at step $\theta(X_i)$, for some $k\in[5]$.
The old vertex $u_{Y_i}$ is adjacent to the arriving vertex $y_i^k$
and nonadjacent to both $w_{i-1}^k$ and $x_i^k$. Hence, by
Observation~\ref{obs:arring}, $y_i^k$ can have neither the color
of $w_{i-1}^k$ nor that of $x_i^k$.
Since $w_{i-1}^k$ has the same role as $y_i^k$, the vertex $y_i^k$
must have an extra color. The only vertex in the table used in the proof of~(\ref{it:close-count}) with the
same role as $y_i^k$ is $x_i^k$, so the color of $y_i^k$ is
distinct from all $12$ colors counted above.

Since the vertices $y_i^1,\ldots,y_i^5$ have pairwise distinct roles,
two such indices would require at least $12+2=14$ extra colors.
Hence, at least four of the vertices $w_{i-1}^k$ have extra colors at
step $\theta(X_i)$. By Lemma~\ref{lem:colors}(\ref{it:stay}), each
of these vertices has had an extra color at every step since its
arrival at $\theta(X_{i-1})$.
\end{proof}

\begin{lemma}\label{lem:pairing}
For every $j\in[3m]$ and $k\in[a_j]$, there is a unique $i\in[n]$
such that $\theta(Z^j_k)=\theta(Y_i)$. Moreover, $i$ and $k$ have
the same parity.
\end{lemma}
\begin{proof}
Let $W=Z^j_k$. By Lemma~\ref{lem:group-order}, there is a unique
$i\in[n]$ such that
\[
  \theta(X_{i-1})<\theta(W)\le\theta(X_i).
\]
At step $\theta(W)$, the vertices $z^j_{k,1},\ldots,z^j_{k,10}$
arrive with ten distinct extra colors by Lemma~\ref{lem:colors}.
By Lemma~\ref{lem:close}(\ref{it:close-w}), at least four of the
vertices $w_{i-1}^1,\ldots,w_{i-1}^5$ have extra colors at this step.
Moreover, their colors are pairwise distinct since their five roles are distinct.

Since $10+4>13$, some $z$-vertex of $W$ has the same color as
$w_{i-1}^\ell$ for some $\ell\in[5]$. By
Lemma~\ref{lem:colors}(\ref{it:base}), the two vertices have the
same role. The role of $w_{i-1}^\ell$ is $C^\ell_{i\bmod 2}$,
whereas the roles of the $z$-vertices of $W$ are
$C^1_{k\bmod 2},\ldots,C^{10}_{k\bmod 2}$. Hence the vertex in
question is $z^j_{k,\ell}$ and $i\bmod 2=k\bmod 2$.

By the definition of $T_i$, the vertex $u_{Y_i}$ is adjacent to
$z^j_{k,\ell}$ and nonadjacent to $w_{i-1}^\ell$. Since
$z^j_{k,\ell}$ arrives at step $\theta(W)$, Observation~\ref{obs:distinguish}
implies that $u_{Y_i}$ also arrives at step $\theta(W)$. Hence,
$\theta(W)=\theta(Y_i)$, as desired.
\end{proof}

We assign each $Z$-group $W$ to the unique \emph{position} $i\in[n]$
such that $\theta(W)=\theta(Y_i)$. To show that each position receives
exactly one $Z$-group, we consider the $3m$ disjoint paths induced by
the $u$-vertices of the $Z$-groups. We call two such vertices
\emph{path neighbors} if they are adjacent in $E_Z$.

\begin{observation}\label{obs:path-neighbors}
If $p$ and $p'$ are distinct $u$-vertices of $Z$-groups, then they
have different sets of path neighbors.
\end{observation}
\begin{proof}
Since each $a_j$ is positive and even, each path has at least two
vertices. Hence, both $p$ and $p'$ have a path neighbor. If $p$ and
$p'$ belong to different paths, their sets of path neighbors are
disjoint and therefore different.

Now suppose that $p$ and $p'$ belong to the same path and have the
same set of path neighbors. Let $v$ be their common path neighbor.
Then $p,v,p'$ occur consecutively on the path. Any vertex immediately
preceding $p$ or following $p'$ in this order would be a path neighbor
of exactly one of them.
Hence, the entire path consists of $p,v,p'$, contradicting the
evenness of its number of vertices.
\end{proof}

To distinguish two vertices that arrive together, we will use a path
neighbor of exactly one of them. We first use the parity statement
of Lemma~\ref{lem:pairing} to show that this neighbor must arrive at
a different step.

\begin{lemma}\label{lem:path-colors}
Let $p,p'$ be distinct $u$-vertices of $Z$-groups.
\begin{enumerate}[(a)]
\item\label{it:path-edge} If $p$ and $p'$ are path neighbors, then
they arrive at different steps. The vertex that arrives first has an
extra color at every step from its arrival up to and including the
arrival of the other vertex.
\item\label{it:path-pair} If $p$ and $p'$ arrive at the same step,
then they have distinct extra colors at this step.
\end{enumerate}
\end{lemma}
\begin{proof}
For~(\ref{it:path-edge}), the two groups containing $p$ and $p'$ are
$Z^j_k$ and $Z^j_{k+1}$ for some $j\in[3m]$ and $k\in[a_j-1]$.
By Lemma~\ref{lem:pairing}, these groups are assigned to positions
of opposite parity. Hence, they arrive at different steps
by Equation~\eqref{eq:xy-order}. By symmetry, we may assume that $p$ arrives first.

When $p'$ arrives, it is adjacent to the old vertex $p$ and
nonadjacent to $s_{A_3}$, since $R(p')=\ca B^3$.
By Observation~\ref{obs:arring}, $p$ cannot have the color of
$s_{A_3}$. As $\rho(p)=A_3$, $p$ has an extra color at this step. By
Lemma~\ref{lem:colors}(\ref{it:stay}), it has had an extra color
at every step since its arrival.

For~(\ref{it:path-pair}), suppose that $p$ and $p'$ arrive at the
same step. Both have extra colors by
Lemma~\ref{lem:colors}(\ref{it:arrive}). By
Observation~\ref{obs:path-neighbors}, some vertex $q$ is a path
neighbor of exactly one of $p,p'$, say $p$. If $p$ and $p'$ had
the same color at this step, then $q$ would also arrive at this
step by Observation~\ref{obs:distinguish}. This contradicts
(\ref{it:path-edge}) applied to $p$ and $q$.
\end{proof}

\begin{lemma}\label{lem:one-per-position}
For every $i\in[n]$, exactly one $Z$-group arrives at step $\theta(Y_i)$.
\end{lemma}
\begin{proof}
Suppose that two distinct $Z$-groups $W,W'$ arrive at step
$\theta(Y_i)$ for some $i\in[n]$. Let $p=u_W$ and $p'=u_{W'}$.
By Lemma~\ref{lem:path-colors}, $p$ and $p'$ are nonadjacent and
have distinct extra colors at this step.
Recall that both have role $A_3$.
We distinguish two cases.

First, suppose that one of them, say $p$, has an old path neighbor
$q$. By Lemma~\ref{lem:path-colors}(\ref{it:path-edge}), $q$ still
has an extra color at step $\theta(Y_i)$. By Observation~\ref{obs:arring}
applied to $qp$, the color of $q$ differs from that of $p$. It also
differs from that of $p'$, since otherwise the same observation
would give $p'p\in E(G)$. Thus $p,p'$ and $q$ use three distinct
extra colors.
At step $\theta(Y_i)$, $u_{Y_i}$ and the ten $z$-vertices of $W$ arrive.
Recall that their $R$-sets are nonempty and their roles are pairwise distinct
and different from $A_3$. Hence, by Lemma~\ref{lem:colors}, they
use $11$ extra colors distinct from the three used by $p,p'$ and $q$.
This gives at least $11+3=14$ extra colors, a contradiction.

Second, suppose that neither $p$ nor $p'$ has an old path neighbor.
By Lemma~\ref{lem:path-colors}(\ref{it:path-edge}), all their path
neighbors are then future vertices at step $\theta(Y_i)$. Each
arrives with some $Y_j$ for $j>i$ by Lemma~\ref{lem:pairing}
and Equation~\eqref{eq:xy-order}, hence strictly after $X_i$.
Consider step $\theta(X_i)$. Each of $p,p'$ has at least one path
neighbor, so both still have extra colors by
Lemma~\ref{lem:path-colors}(\ref{it:path-edge}).
Moreover, by Observation~\ref{obs:path-neighbors}, some future vertex
is adjacent to exactly one of $p,p'$. Thus their colors are still
distinct by Observation~\ref{obs:distinguish}.
By Lemma~\ref{lem:close}(\ref{it:close-count}), vertices with roles
different from $A_3$ use at least $12$ extra colors at this step.
By Lemma~\ref{lem:colors}(\ref{it:base}), neither of the two colors
of $p,p'$ is among these $12$ colors. This gives at least $12+2=14$
extra colors, again a contradiction.

Thus each position receives at most one $Z$-group. By
Lemma~\ref{lem:pairing}, every $Z$-group is assigned to a position.
Since there are $\sum_{j=1}^{3m}a_j=n$ such groups and $n$ positions,
each position receives exactly one $Z$-group.
\end{proof}

For each $i\in[n]$, let $\alpha_i$ be the unique $Z$-group arriving
at step $\theta(Y_i)$. We divide the sequence $\alpha_1,\ldots,\alpha_n$
into $m$ consecutive intervals of length $b$. More precisely, for
each $i\in[m]$, let $I_i=[(i-1)b+1,ib]$ be the set of positions
in the $i$-th interval. To recover the partition, we do not need the
groups of each item to occur consecutively or in order of increasing
subscript. It suffices to prove the following lemma.

\begin{lemma}\label{lem:one-interval}
For every $j\in[3m]$, all groups $Z^j_1,\ldots,Z^j_{a_j}$ occur
in the same interval of $\alpha_1,\ldots,\alpha_n$.
\end{lemma}
\begin{proof}
Consider a position $i\in[n-1]$ divisible by $b$. Suppose that there is
an edge $u_{\alpha_k}u_{\alpha_\ell}\in E_Z$ with $k\le i<\ell$.
By the definition of $\alpha_1,\ldots,\alpha_n$ and Equation~\eqref{eq:xy-order},
\[
  \theta(\alpha_k)=\theta(Y_k)<\theta(X_i)
      <\theta(Y_\ell)=\theta(\alpha_\ell).
\]
Hence, $u_{\alpha_k}$ has an extra color at step $\theta(X_i)$ by
Lemma~\ref{lem:path-colors}(\ref{it:path-edge}). Since $b$ divides
$i$, Lemma~\ref{lem:close}(\ref{it:close-count}) implies that all
$13$ extra colors at this step are used by vertices with roles
different from $A_3$. This contradicts
Lemma~\ref{lem:colors}(\ref{it:base}), since $\rho(u_{\alpha_k})=A_3$.

Thus no edge of $E_Z$ has its endpoints in groups assigned to
different intervals. For each $j\in[3m]$, the vertices
$u_{Z^j_1},\ldots,u_{Z^j_{a_j}}$ form a connected path in $E_Z$.
Hence, all groups of item $j$ occur in the same interval.
\end{proof}

For each $i\in[m]$, let $P_i$ consist of all indices $j\in[3m]$
such that $Z^j_1$ occurs at a position in $I_i$.

\begin{lemma}\label{lem:partition}
The family $\ca P=\{P_i\sep i\in[m]\}$ is a partition of $[3m]$
into triples such that for every $\{j,k,\ell\}\in\ca P$,
we have $a_j+a_k+a_\ell=b$.
\end{lemma}
\begin{proof}
Each $Z$-group occurs exactly once in $\alpha_1,\ldots,\alpha_n$
by Lemmas~\ref{lem:pairing} and~\ref{lem:one-per-position}.
In particular, each $j\in[3m]$ belongs to exactly one $P_i$.

Fix $i\in[m]$. By Lemma~\ref{lem:one-interval}, item $j$ contributes
all $a_j$ of its groups to the positions in $I_i$ if $j\in P_i$,
and none otherwise. Counting the groups in these positions gives
\[
  \sum_{j\in P_i}a_j=|I_i|=b.
\]
Since $a_j<b/2$ for every $j\in[3m]$, the set $P_i$ has at least
three elements. Since $a_j>b/4$ for every $j\in[3m]$, it has at most
three elements. Therefore, $P_i$ is a triple of the required total size.
\end{proof}

Hence, $\ca I$ is a YES-instance whenever $\cw(G)\le 92$.
Together with the construction in Section~\ref{sub:p-to-e}, this
proves Theorem~\ref{thm:main}.

\bibliography{biblio}

\end{document}